# Anti-dissipation by inter-magnet pumping

Kai Zhang[1†], Y. X. Niu[1†], Peng-Lu Zhao[2], Tianxu Zhang[1], Yang Meng[3,4*], L. Chen[5], Hong-Wu Zhao[3,4,6], C. H. Back[5,7,8], Arne Brataas[9*], Qian Niu[2*] & J. Li[1*]

[1]*International Center for Quantum Materials, School of Physics, Peking University, Beijing 100871, China*

[2]*Department of Physics, University of Science and Technology of China, Hefei 230026, China*

[3]*Beijing National Laboratory for Condensed Matter Physics, Institute of Physics, Chinese Academy of Sciences, Beijing 100190, China*

[4]*School of Physical Sciences, University of Chinese Academy of Sciences, Beijing 100049, China*

[5]*Department of Physics, Technical University of Munich, Munich, Germany*

[6]*Songshan Lake Materials Laboratory, Dongguan 523808, China*

[7]*Munich Center for Quantum Science and Technology, Munich, Germany*

[8]*Center for Quantum Engineering, Technical University of Munich, Munich, Germany*

[9]*Center for Quantum Spintronics, Department of Physics, Norwegian University of Science and Technology, NO-7491 Trondheim, Norway*

†These authors contributed equally: Kai Zhang, Y. X. Niu

*Correspondence to: ymeng@iphy.ac.cn, Arne.Brataas@ntnu.no, niuqian@ustc.edu.cn, jiali83@pku.edu.cn

Dissipation plays a crucial role in spin dynamics and is known to be positively correlated with spin-current output[1,2]. Generating a spin-current inherently leads to dissipation from its source. This unavoidable dissipation poses a significant challenge to achieving high-efficiency and low-loss applications[3,4]. Despite considerable efforts to overcome the technological barriers associated with dissipation[5,6], the ideal solution would be to discover a new mechanism that allows spin-current production to generate anti-dissipation. In other words, this mechanism would enable the generation of spin current production to reduce the total dissipation of its source. However, such a counterintuitive phenomenon of anti-dissipation remains undiscovered. In this study, we demonstrate a novel phenomenon of anti-dissipation that results from spin-current output in an artificial ferrimagnet. Understanding this unexpected phenomenon involves a complex mechanism that includes inter-magnet pumping and damping within the ferrimagnetic multilayer. Remarkably, we observe a significant enhancement in the efficiency of the spin-current output, quantified in terms of the effective spin mixing conductance, which occurs alongside the anti-dissipation. These findings challenge the current understanding of spin dynamics and pave the way for new high-efficiency applications in spintronics.

To improve the output efficiency of a system, the main goal is to minimize energy dissipation[7]. Typically, generating an output results in energy loss from the source, which creates a fundamental limitation that reduces overall efficiency. In this context, an output that counters dissipation, essentially reducing the total energy loss from its source, would represent a groundbreaking advancement and an optimal solution for high-efficiency applications, even though this concept remains largely unexplored. In magnetic systems, the phenomenological damping term in the Landau-Lifshitz-Gilbert (LLG) equation captures this dissipation[8,9]. When a ferromagnetic resonator is connected to a non-magnetic metal (NM), a phenomenon known as spin-pumping occurs[10,11]. This effect generates a spin current, which is associated with non-local damping, thereby increasing total dissipation and attenuating the resonance[12]. This unavoidable damping is a significant disadvantage for achieving high efficiency in spintronic applications[4].

The spin dynamics in two-sublattice magnets are significantly more complex than in simple ferromagnets, offering additional degrees of freedom[13,14]. It is crucial to investigate whether a spin-current output can induce anti-dissipation in a two-sublattice magnetic system. In other words, we need to determine if generating a spin current can reduce total dissipation. However, there have been no theoretical or experimental studies conducted on this topic.

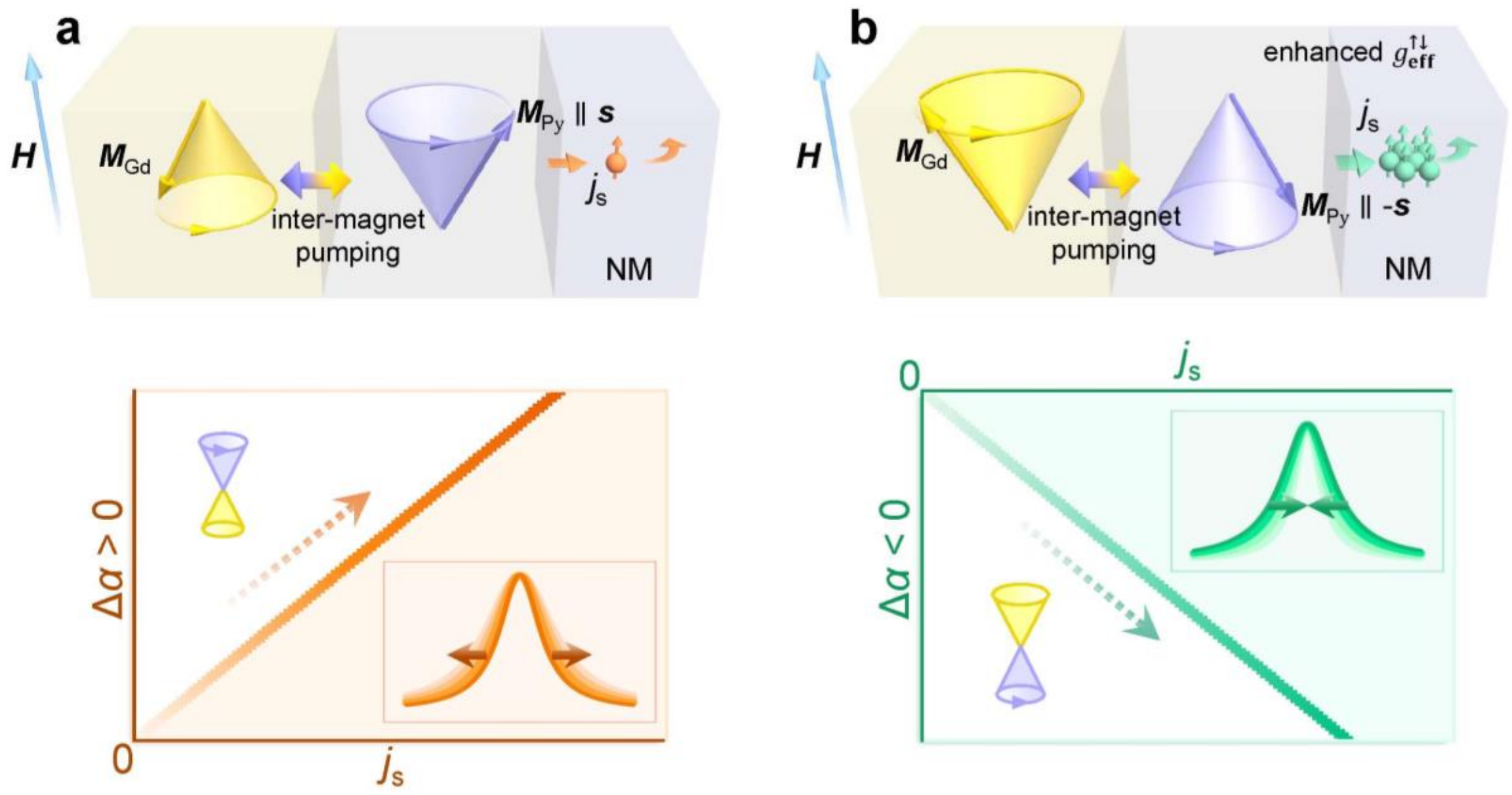

**Fig. 1| Schematic of spin pumping from a ferrimagnetic resonator in two scenarios.** The ferrimagnetic resonator is an artificial ferrimagnet (FiM) comprising Py ($Ni_{81}Fe_{19}$) and Gd layers. The Py layer is in proximity to the non-magnetic metal (NM). The ferrimagnetic resonator can inject a spin current $j_s$ into the NM, a process known as spin pumping. **a**, In the first scenario when $M_{Gd} < M_{Py}$, $\boldsymbol{M}_{Py}$ parallels the external magnetic field $\boldsymbol{H}$ (i.e., Py-aligned phase). The spin polarization $\boldsymbol{s}$ of the dc spin current is parallel to the $\boldsymbol{M}_{Py}$ equilibrium direction. Such right-handed spin pumping increases the total damping, i.e., inducing dissipation in the FiM resonator. The increase of the total damping ($\Delta\alpha > 0$) is monotonic with the spin current $j_s$. The linewidth of the FiM resonance spectrum increases. **b**, In the second scenario of $M_{Gd} > M_{Py}$, $\boldsymbol{M}_{Gd}$ parallels the external field $\boldsymbol{H}$ (i.e., Gd-aligned phase). The spin polarization $\boldsymbol{s}$ of the DC spin current is antiparallel to the $\boldsymbol{M}_{Py}$ equilibrium direction. Such left-handed spin pumping reduces the total damping, i.e., inducing anti-dissipation in the FiM resonator. The reduction of the total damping

($\Delta\alpha < 0$) is monotonically related to the spin current $j_{\mathrm{s}}$. The linewidth of the FiM resonance spectrum decreases. Although the spin polarization $\boldsymbol{s}$ of the spin current remains unchanged with respect to the $\boldsymbol{H}$ direction, the relative orientation between the spin polarization $\boldsymbol{s}$ and the $\boldsymbol{M}_{\mathrm{Py}}$ equilibrium direction is opposite in the two scenarios. Namely, the spin polarization $\boldsymbol{s}$ is aligned with the minority spin states of Py in the Py-aligned phase, while the spin polarization $\boldsymbol{s}$ is aligned with the majority spin states of Py in the Gd-aligned phase. The inter-magnet pumping between Gd and Py is crucial in the FiM dynamics.

## Determination of the damping parameter of ferrimagnetic multilayers

To perform a control experiment in a two-sublattice magnetic system, we construct an artificial ferrimagnetic Py(2.5)/Gd(3)/Py(2.5)/Gd(3)/Py(2.5)/Cu(3)/Pt(8) multilayer (in nm) as the ferrimagnetic resonator (hereafter simplified as FiM/Cu/Pt)[15]. Concurrently, a FiM/Cu(8) multilayer is fabricated as a reference sample. There is a strong antiferromagnetic (AFM) coupling between the magnetic moments of Py ($\boldsymbol{M}_{\mathrm{Py}}$) and Gd ($\boldsymbol{M}_{\mathrm{Gd}}$) at the Py/Gd interfaces[16,17]. The different temperature evolutions of $\boldsymbol{M}_{\mathrm{Py}}$ and $\boldsymbol{M}_{\mathrm{Gd}}$ result in a compensation temperature ($T_M$ = 80 K) at which the net moment ($\boldsymbol{M}_{\mathrm{net}} = \boldsymbol{M}_{\mathrm{Py}} + \boldsymbol{M}_{\mathrm{Gd}}$) drops to zero (Supplementary Section 1). Above $T_M$, $\boldsymbol{M}_{\mathrm{Py}}$ is parallel to the external field $\boldsymbol{H}$ and dominates over $\boldsymbol{M}_{\mathrm{Gd}}$ in the dynamics (Fig. 1a, the Py-aligned phase). Below $T_M$, $\boldsymbol{M}_{\mathrm{Gd}}$ dominates the dynamics, and $\boldsymbol{M}_{\mathrm{Py}}$ is antiparallel to $\boldsymbol{H}$ (Fig. 1b, Gd-aligned phase)[15]. Given the antiparallel alignment between $\boldsymbol{M}_{\mathrm{Py}}$ and $\boldsymbol{M}_{\mathrm{Gd}}$ in their dynamics, this precession mode is analogous to ferromagnetic resonance (FMR) with a net moment. Since $\boldsymbol{M}_{\mathrm{Py}}$ and $\boldsymbol{M}_{\mathrm{Gd}}$ are spatially separated in the FiM multilayer, only the outermost Py layer (in proximity to the Cu/Pt) directly contributes to the spin pumping into the Pt (details are in Ref. 18). The above approach allows us to study the spin pumping and damping of FiM/Cu/Pt in the Py-aligned and Gd-aligned phases (i.e., $\boldsymbol{M}_{\mathrm{Py}}$ is aligned parallel or antiparallel to $\boldsymbol{H}$). Despite the opposite $\boldsymbol{M}_{\mathrm{Py}}$ directions in these two scenarios, in the conventional spin-pumping theory, the Py-pumped spin current exhibits the same spin polarization owing to the equivalence of $\boldsymbol{M}_{\mathrm{Py}} \times \mathrm{d}\boldsymbol{M}_{\mathrm{Py}}/\mathrm{d}t$ and $(-\boldsymbol{M}_{\mathrm{Py}}) \times \mathrm{d}(-\boldsymbol{M}_{\mathrm{Py}})/\mathrm{d}t$ in the context of spin pumping[13]. Note that a sufficiently strong magnetic field could induce a transition to a twisted state (Supplementary Section 1). We restrict the range of $H$ for the FMR experiment to ensure the perfectly antiparallel alignment between $\boldsymbol{M}_{\mathrm{Py}}$ and $\boldsymbol{M}_{\mathrm{Gd}}$[19], i.e., the damping measurements are conducted solely in the FMR mode.

Figure 2a shows the FMR spectra of FiM/Cu/Pt and FiM/Cu samples at $T$ = 150 K (Py-aligned phase). By fitting the spectra using a derivative of a Lorentzian lineshape, we extract the FMR linewidth $\Delta H$ (Methods). We also observe a positive FMR-induced voltage spectrum $V(H)$, including contributions from spin pumping and concomitant effects[20], with a linewidth consistent with the FMR linewidth (Fig. 2c). The FMR spectra and FMR-induced $V(H)$ with the extended range of $H$ can be found in Extended Data Fig. 1. As shown in Fig. 2e, the linear FMR frequency ($f$) dependence of $\Delta H$ is fitted by $\Delta H = \Delta H_0 + 2\pi f\alpha/\gamma_{\mathrm{eff}}$ to extract the damping parameter $\alpha$[21]. Here $\Delta H_0$ is the inhomogeneous linewidth. The effective gyromagnetic ratio $\gamma_{\mathrm{eff}}$ is extracted in the fitting (Supplementary Section 2). The larger slope corresponds to a larger $\alpha$ of FiM/Cu/Pt ($\alpha_{\mathrm{FiM/Cu/Pt}} = 0.043$), compared to the smaller $\alpha_{\mathrm{FiM/Cu}} = 0.035$ of FiM/Cu. The change in $\alpha$ ($\Delta\alpha = \alpha_{\mathrm{FiM/Cu/Pt}} - \alpha_{\mathrm{FiM/Cu}} = 0.008$) quantifies the spin pumping from the FiM into the Pt layer. However, an abnormal result is observed in the FMR spectra at $T$ = 20 K (Gd-aligned phase). The $\Delta H$ of the FiM/Cu/Pt spectrum becomes *narrower* with respect to the FiM/Cu spectrum (Fig. 2b).

Meanwhile, a positive $V(H)$ is observed (Fig. 2d). As shown in Fig. 2f, the linear fitting yields a smaller $\alpha_{\text{FiM/Cu/Pt}}$ than $\alpha_{\text{FiM/Cu}}$ at $T$ = 20 K (i.e. a negative $\Delta\alpha = \alpha_{\text{FiM/Cu/Pt}} - \alpha_{\text{FiM/Cu}} = -0.019$). Phenomenologically, spin pumping enables a magnetic system to output a spin current to the NM system, which invariably causes an increase in damping. Thus, it is well known that $\Delta\alpha$ should always be positive[1]. Accordingly, the negative change in the damping coefficient, $\Delta\alpha$, observed in the Gd-aligned phase signifies a reduction in the FiM damping when outputting a spin current. This counterintuitive phenomenon suggests an unknown source that we hypothesize is related to dynamical inter-magnet pumping in artificial ferrimagnets.

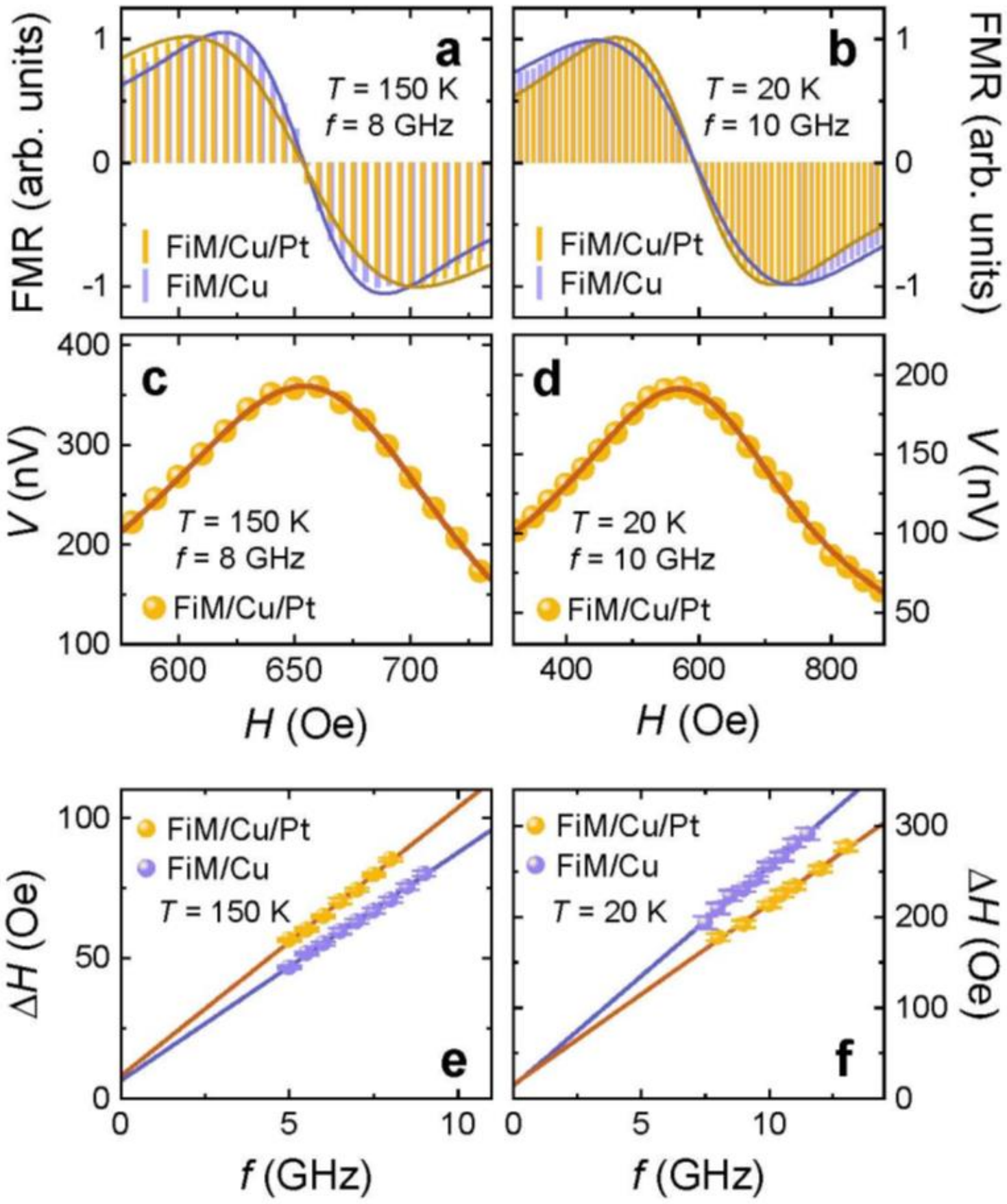

**Fig. 2| Determination of the damping parameter $\alpha$. a**,**b**, The FMR spectra of FiM/Cu/Pt and FiM/Cu samples at $T$ = 150 K (**a**) and $T$ = 20 K (**b**). The FMR linewidth $\Delta H$ can be extracted by fitting the spectra. **c**,**d**, The FMR-induced voltage ($V$) is measured in the FiM/Cu/Pt at $T$ = 150 K (**c**) and $T$ = 20 K (**d**). The FMR spectra and FMR-induced $V(H)$ of FiM/Cu/Pt exhibit a consistent $\Delta H$. **e**,**f**, The linear frequency dependence of $\Delta H$ at $T$ = 150 K (**e**) and at $T$ = 20 K (**f**). The slope of the linear dependence corresponds to $\alpha_{\text{FiM/Cu/Pt}}$ and $\alpha_{\text{FiM/Cu}}$. $\Delta\alpha$ ($\alpha_{\text{FiM/Cu/Pt}} - \alpha_{\text{FiM/Cu}}$) is positive at $T$ = 150 K, but becomes *negative* at $T$ = 20 K.

## Spin pumping effect on ferrimagnetic damping

To examine the source of the negative $\Delta\alpha$, we measure the Pt thickness-dependent $\Delta\alpha$ in a series of FiM/Cu/Pt samples ($0.5 \text{ nm} \leq t_{\text{Pt}} \leq 8 \text{ nm}$). As shown in Fig. 3a, $\Delta\alpha$ increases (decreases) rapidly as a function of $t_{\text{Pt}}$ and reaches a saturation value of $\Delta\alpha > 0$ ($\Delta\alpha < 0$) at $t_{\text{Pt}} \approx 2$ nm for $T$

= 150 K ($T$ = 20 K). Thus, the emergence of the negative $\Delta\alpha$ at $T$ = 20 K is confirmed over the entire $t_{\mathrm{Pt}}$ range. As a counterpart to $\Delta\alpha$, the normalized spin-pumping signal $\tilde{V}_{\mathrm{SP}}$ is retrieved in a field-angle-dependent measurement (see Methods for details on measurements and normalization)[20]. As shown in Fig. 3b, $\tilde{V}_{\mathrm{SP}}$ are both positive for $T$ = 150 K and $T$ = 20 K, confirming that the spin polarization of the spin current remains unchanged when the $\boldsymbol{M}_{\mathrm{Py}}$ equilibrium direction is reversed between these two scenarios (see Fig. 1). This is expected for the Py-pumped spin current, given the equivalence of $\boldsymbol{M}_{\mathrm{Py}} \times \mathrm{d}\boldsymbol{M}_{\mathrm{Py}}/\mathrm{d}t$ and $(-\boldsymbol{M}_{\mathrm{Py}}) \times \mathrm{d}(-\boldsymbol{M}_{\mathrm{Py}})/\mathrm{d}t$ in the context of spin pumping. It is noteworthy that an enhanced $\tilde{V}_{\mathrm{SP}}$ is observed for $T$ = 20 K compared to $T$ = 150 K, suggesting a stronger spin pumping effect at $T$ = 20 K. Furthermore, the $t_{\mathrm{Pt}}$-dependent $\Delta\alpha$ and $\tilde{V}_{\mathrm{SP}}$ can be described quantitatively by considering the interfacial spin backflow[22,23]. As shown in Fig. 3b, the effective spin-mixing conductance $g_{\mathrm{eff}}^{\uparrow\downarrow}$ can be obtained by calculating $\tilde{V}_{\mathrm{SP}}$ (Methods). $g_{\mathrm{eff}}^{\uparrow\downarrow}$ is $13.8 \pm 0.3$ $\mathrm{nm}^{-2}$ at $T$ = 150 K, which coincides with the reported values[24,25]. In contrast, we find a significantly enhanced $g_{\mathrm{eff}}^{\uparrow\downarrow}$ of $85.8 \pm 1.7$ $\mathrm{nm}^{-2}$ at $T$ = 20 K. In single ferromagnets, $g_{\mathrm{eff}}^{\uparrow\downarrow}$ depends primarily on the interface region, i.e., on the Py/Cu and Cu/Pt interfaces and the spin resistance of Cu in our FiM/Cu/Pt sample[24,26]. Thanks to the design of the artificial FiM, the contribution of the interface region can be measured separately with a Py/Cu/Pt reference sample. The results show that the interface region (i.e., Py/Cu/Pt) contributes to a temperature-independent $g_{\mathrm{eff}}^{\uparrow\downarrow}$ (Supplementary Section 3). Therefore, the significantly enhanced $g_{\mathrm{eff}}^{\uparrow\downarrow}$ of FiM/Cu/Pt at $T$ = 20 K is not due to any temperature-dependent effect of the interface region.

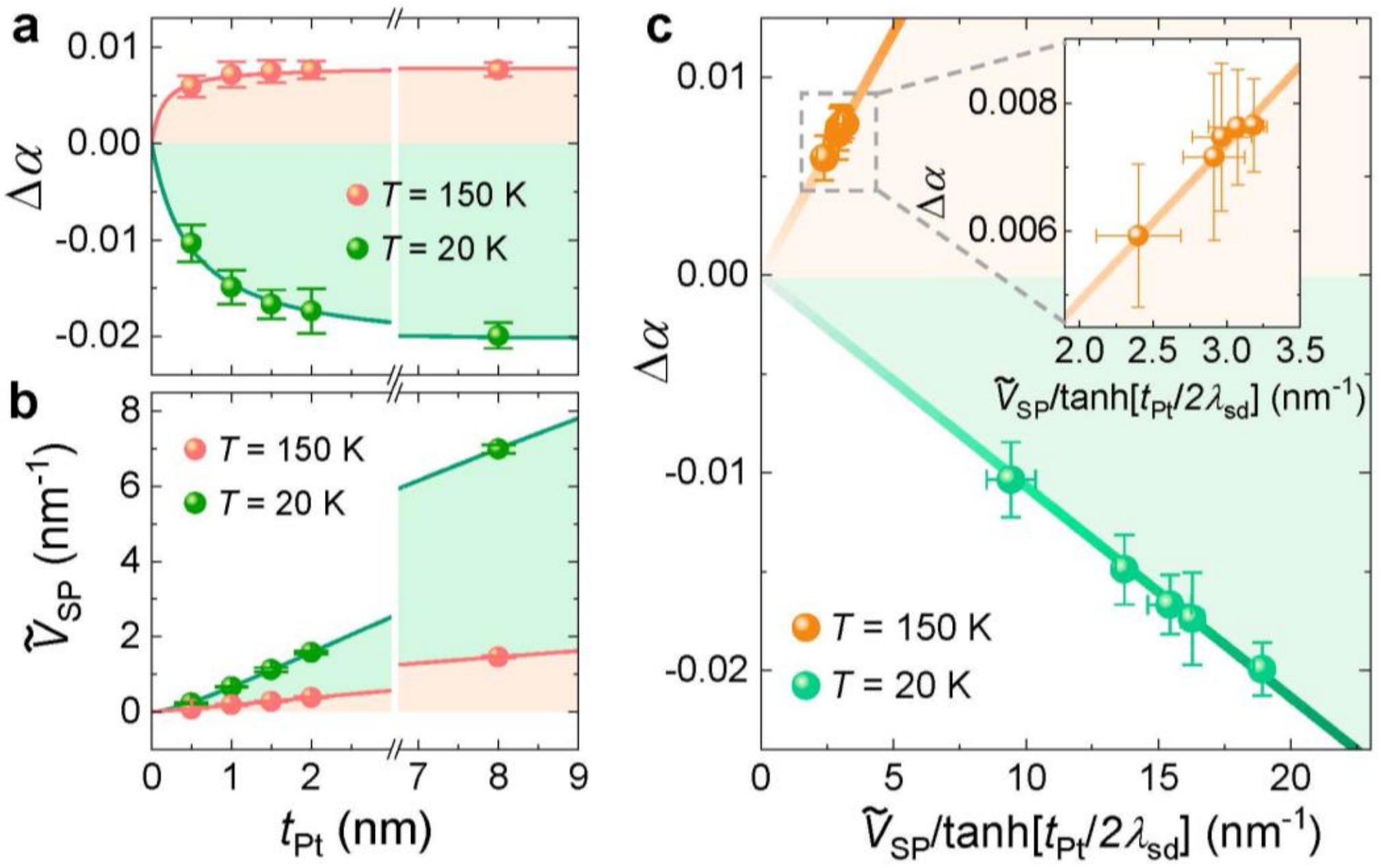

**Fig. 3| Correspondence between $\Delta\alpha$ and $\tilde{V}_{\mathrm{SP}}$ (normalized spin pumping voltage).** **a**,**b**, The Pt thickness ($t_{\mathrm{Pt}}$) dependence of $\Delta\alpha$ (**a**) and $\tilde{V}_{\mathrm{SP}}$ (**b**) for $T$ = 150 K and $T$ = 20 K. The solid lines in **a** and **b** are the fittings using Eqs. 7 and 8 (Methods). **c**, The linear dependence of $\Delta\alpha$ on $\tilde{V}_{\mathrm{SP}}/\tanh\left(\frac{t_{\mathrm{Pt}}}{2\lambda_{\mathrm{sd}}}\right)$. Inset is an enlarged view of the data at $T$ = 150 K for better visualization. Here $\tilde{V}_{\mathrm{SP}}/\tanh\left(\frac{t_{\mathrm{Pt}}}{2\lambda_{\mathrm{sd}}}\right)$ quantifies the amplitude of spin pumping $j_{\mathrm{s}}$. Such linear dependence unambiguously demonstrates that $\Delta\alpha$ is the consequence of the spin pumping $j_{\mathrm{s}}$ of the FiM.

Note that the term $\tanh\left(\frac{t_{\mathrm{Pt}}}{2\lambda_{\mathrm{sd}}}\right)$ quantifies the spin diffusion inside the Pt layer (Methods)[27]. Thus $\tilde{V}_{\mathrm{SP}}/\tanh\left(\frac{t_{\mathrm{Pt}}}{2\lambda_{\mathrm{sd}}}\right)$ normalizes the effect of spin diffusion and exclusively quantifies the amplitude of the spin current $j_{\mathrm{s}}$ across the Cu/Pt interface, which approximates the amplitude of $j_{\mathrm{s}}$ pumped by the FiM. As shown in Fig. 3c, $\Delta\alpha$ is linearly proportional to $\tilde{V}_{\mathrm{SP}}/\tanh\left(\frac{t_{\mathrm{Pt}}}{2\lambda_{\mathrm{sd}}}\right)$ for both $T$ = 150 K and $T$ = 20 K, unambiguously confirming that spin pumping $j_{\mathrm{s}}$ is related to $\Delta\alpha$. In particular, in the Gd-aligned phase at $T$ = 20 K, the linear dependence of the negative $\Delta\alpha$ on $j_{\mathrm{s}}$ provides unequivocal evidence that the negative $\Delta\alpha$ is exclusively attributed to the output of $j_{\mathrm{s}}$. This result unambiguously demonstrates a counterintuitive phenomenon of anti-dissipation from the $j_{\mathrm{s}}$ output, and the anti-dissipation can be quantified accordingly by the negative $\Delta\alpha$.

Figure 3 presents two key experimental results of this work. First, a negative $\Delta\alpha$ is consistently observed at $T$ = 20 K as a result of the $j_{\mathrm{s}}$ output. We present the possible underlying mechanism in the following section. Second, $g_{\mathrm{eff}}^{\uparrow\downarrow}$ is six times larger at $T$ = 20 K than at $T$ = 150 K. The complete interpretation of the enhanced $g_{\mathrm{eff}}^{\uparrow\downarrow}$ requires a quantum scattering theory of spin pumping, inter-magnet pumping, and transport equations for the angular momentum flow carried via electrons and phonons. This is beyond the scope of this work (Supplementary Section 4)[28].

## The crucial role of inter-magnet pumping

To describe our FiM system, we define the magnetization dynamics of the FiM sample using two coupled Landau-Lifshitz-Gilbert (LLG) equations. These equations include the often-overlooked inter-magnet terms (for more details, please refer to Supplementary Section 5). Building on the methodology outlined in the reference[29], we can express the effective damping of the FiM sample as

$$\alpha_{\mathrm{FiM}} = \left(2\gamma_{\mathrm{Py}}M_{\mathrm{Gd}}\alpha_{\mathrm{Gd}} + 3\gamma_{\mathrm{Gd}}M_{\mathrm{Py}}\alpha_{\mathrm{Py}} - 8\sqrt{\gamma_{\mathrm{Gd}}\gamma_{\mathrm{Py}}M_{\mathrm{Gd}}M_{\mathrm{Py}}}\alpha_{\mathrm{inter}}\right)/\left|2\gamma_{\mathrm{Py}}M_{\mathrm{Gd}} - 3\gamma_{\mathrm{Gd}}M_{\mathrm{Py}}\right|. \tag{1}$$

$\gamma_{\mathrm{Gd}} = 2.62$ GHz/kOe and $\gamma_{\mathrm{Py}} = 2.88$ GHz/kOe are the gyromagnetic ratios[30], $\alpha_{\mathrm{Gd}}$ and $\alpha_{\mathrm{Py}}$ are the intra-magnet damping parameters for Gd and Py. Importantly, $\alpha_{\mathrm{inter}} = \beta_{\mathrm{FiM}}\sqrt{\alpha_{\mathrm{Gd}}\alpha_{\mathrm{Py}}}$ is the off-diagonal term that results from inter-magnet pumping in the FiM multilayer[31]. The simplest form of inter-magnet pumping at the Gd/Py interface involves cross-terms of the form $\boldsymbol{M}_{\mathrm{Py}} \times \mathrm{d}\boldsymbol{M}_{\mathrm{Gd}}/\mathrm{d}t$ and $\boldsymbol{M}_{\mathrm{Gd}} \times \mathrm{d}\boldsymbol{M}_{\mathrm{Py}}/\mathrm{d}t$ in the LLG equations[14, 32]. Inter-magnet pumping can rebalance the dissipation of angular momentum between two magnets. Furthermore, this process can generate spin and charge currents and significantly enhance angular momentum transfer efficiency from the magnetization to the electrons or phonons. $\beta_{\mathrm{FiM}}$ is the coefficient that quantifies the strength of $\alpha_{\mathrm{inter}}$ ($0 \leq \beta_{\mathrm{FiM}} \leq 1$). The FiM multilayer contains two Gd layers and three Py layers, corresponding to four Gd/Py interfaces. This architecture is carefully designed to realize a compensated ferrimagnetic order and to enable observation of the anti-dissipation phenomenon[15]. Additionally, inter-magnet pumping can also induce positive or negative Gd/Py interface contributions to the “bulk” damping parameters $\alpha_{\mathrm{Gd}}$ and $\alpha_{\mathrm{Py}}$.

Figure 4a exhibits $\alpha_{\mathrm{FiM}}$ as a function of temperature, determined in the FMR experiments and in the calculations using Eq. (1). The parameters of $M_{\mathrm{Gd}}$, $M_{\mathrm{Py}}$, $\alpha_{\mathrm{Gd}}$, $\alpha_{\mathrm{Py}}$ are obtained in the experiments (Supplementary Fig. S5). $\beta_{\mathrm{FiM}}$ is the only fitting parameter in the calculations. The calculated $\alpha_{\text{FiM}}$ aligns well with the experimentally retrieved $\alpha_{\text{FiM/Cu}}$. Meanwhile, the calculated $\alpha_{\text{FiM}}$ with zero $\alpha_{\text{inter}}$ ($\beta_{\text{FiM}} = 0$) is considerably larger than $\alpha_{\text{FiM/Cu}}$ over the entire temperature range. This result clearly evidences the existence of $\alpha_{\text{inter}}$ in the FiM dynamics. In contrast to homogeneous FiM materials, $\boldsymbol{M}_{\text{Py}}$ and $\boldsymbol{M}_{\text{Gd}}$ are spatially separated by the Py/Gd interfaces in the FiM multilayer. In this sense, if electrons transport angular momentum, the inter-magnet pumping (i.e. $\alpha_{\text{inter}}$) is restricted by the spin diffusion length of Py and Gd ($\lambda_{\text{Py}}$ and $\lambda_{\text{Gd}}$). It is well known that Elliott-Yafet is the dominant spin relaxation mechanism in nominally pure metals[33], thereby $\lambda_{\text{Py}}$ and $\lambda_{\text{Gd}}$ are expected to increase at low temperatures ($\lambda_{\text{Py}} > 4$ nm and $\lambda_{\text{Gd}} > 10$ nm)[34,35]. Therefore, strong inter-magnet pumping (i.e., a strong $\alpha_{\text{inter}}$) is expected at low temperatures, which should be markedly weakened when increasing temperature. Such a temperature dependence of $\alpha_{\text{inter}}$ is demonstrated in the form of the temperature-dependent $\beta_{\text{FiM}}$ (see Supplementary Fig. S5d), evidencing the non-local nature of $\alpha_{\text{inter}}$ in the FiM multilayer. A greater degree of coincidence between $1/\rho_{\text{Gd}}$ and $\beta_{\text{FiM}}$ indicates a more prominent role of the inter-magnet pumping into the Gd (Supplementary Section 5).

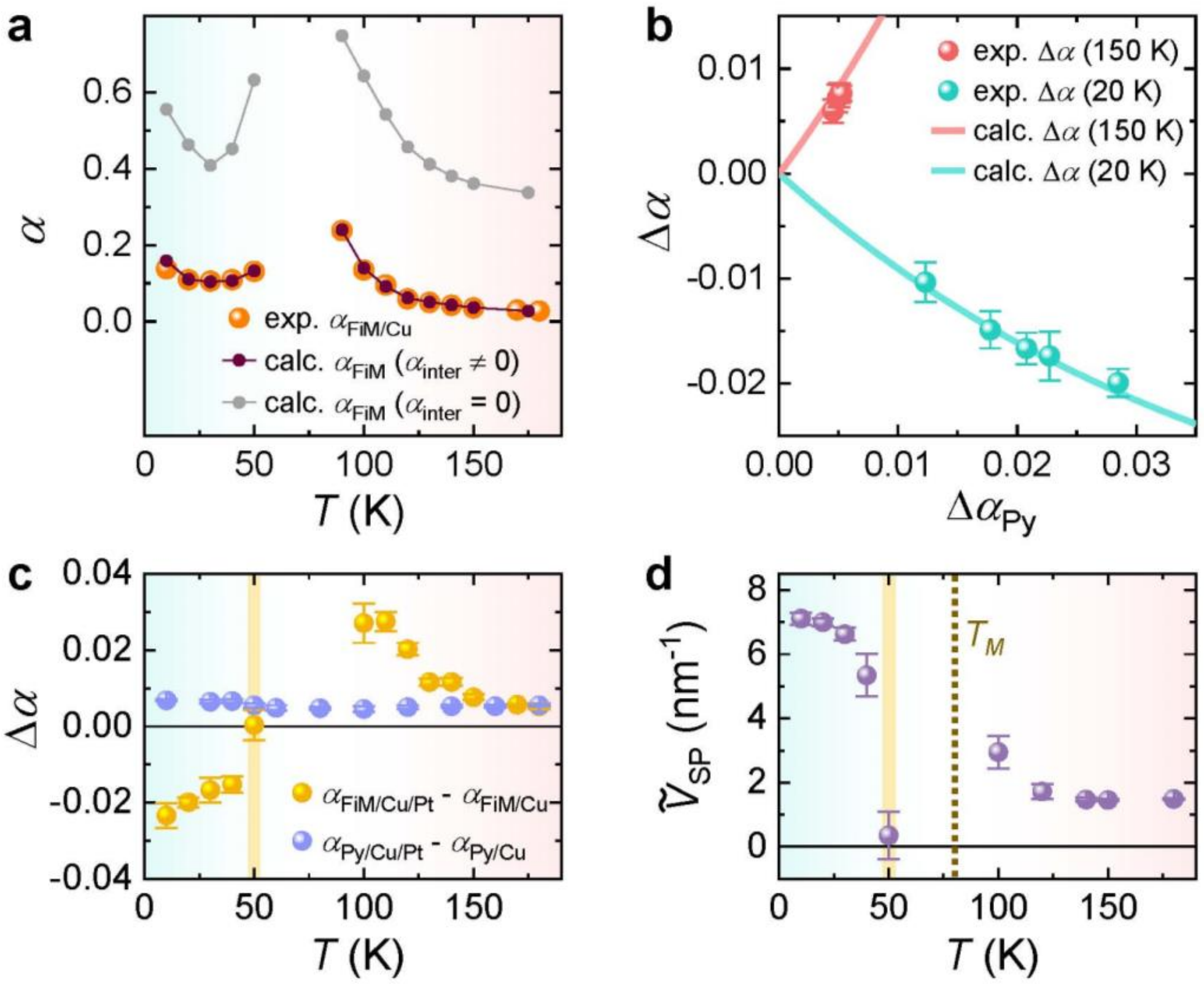

**Fig. 4| The damping parameters determined in the calculations compared with the experimental values. a**, The temperature-dependent $\alpha_{\text{FiM}}$ calculated with $\alpha_{\text{inter}} \neq 0$ and $\alpha_{\text{inter}} = 0$. The agreement between the calculated $\alpha_{\text{FiM}}$ ($\alpha_{\text{inter}} \neq 0$) and the experimentally obtained $\alpha_{\text{FiM/Cu}}$ shows the crucial role of $\alpha_{\text{inter}}$ in FiM damping. **b**, $\Delta\alpha$ due to spin pumping $\Delta\alpha_{\text{Py}}$ is calculated for $T$ = 150 K and $T$ = 20 K. An excellent agreement between the computed $\Delta\alpha$ and the experimental values is presented. The above results clearly show that the negative $\Delta\alpha$ is not feasible if $\alpha_{\text{inter}} = 0$. **c**, The temperature-dependent $\Delta\alpha$ of the FiM samples and the reference Py samples. **d**, The temperature-dependent $\tilde{V}_{\text{SP}}$ of the FiM/Cu/Pt. The temperature dependence of $\Delta\alpha$ for $T$ >

$T_M$ can be well understood using Eq. (2). The negligible tiny $\Delta\alpha$ and $\tilde{V}_{\mathrm{SP}}$ at $T$ = 50 K, which are represented by vertical lines in **c** and **d**, arise from the hybridization of two chiral modes.

Considering the spin pumping from the Py into non-magnetic metals (NMs), a non-local damping term $\Delta\alpha_{\mathrm{Py}}$ should be added to $\alpha_{\mathrm{Py}}$. Then the spin pumping induced $\Delta\alpha$ can be calculated as

$$\Delta\alpha = \left[\gamma_{\mathrm{Gd}} M_{\mathrm{Py}} \Delta\alpha_{\mathrm{Py}} - 2\beta_{\mathrm{FiM}} \sqrt{\gamma_{\mathrm{Gd}} \gamma_{\mathrm{Py}} M_{\mathrm{Gd}} M_{\mathrm{Py}}} \left( \sqrt{\alpha_{\mathrm{Gd}} \left( \alpha_{\mathrm{Py}} + \beta_{\mathrm{Py}} \Delta\alpha_{\mathrm{Py}} \right)} - \sqrt{\alpha_{\mathrm{Gd}} \alpha_{\mathrm{Py}}} \right) \right] \Big/ \left| 2\gamma_{\mathrm{Py}} M_{\mathrm{Gd}} - 3\gamma_{\mathrm{Gd}} M_{\mathrm{Py}} \right|. \quad (2)$$

Here we hypothesize that $\Delta\alpha_{\mathrm{Py}}$ can also affect $\alpha_{\mathrm{inter}}$. Note that the non-local damping $\Delta\alpha_{\mathrm{Py}}$ scales inversely with the Py thickness[4,11]. Spin pumping at the Py/NM interface contributes to the effective damping in $\alpha_{\mathrm{Py}}$, the strength of which decays within the Py layer. Therefore, $\Delta\alpha_{\mathrm{Py}}$ is expected to make an attenuated contribution to $\alpha_{\mathrm{inter}}$[14], i.e. $\alpha_{\mathrm{inter}} = \beta_{\mathrm{FiM}} \sqrt{\alpha_{\mathrm{Gd}} \left( \alpha_{\mathrm{Py}} + \beta_{\mathrm{Py}} \Delta\alpha_{\mathrm{Py}} \right)}$. Figure 4b shows the calculated $\Delta\alpha$ using the parameters of $T$ = 150 K and $T$ = 20 K. The coefficient $\beta_{\mathrm{Py}}$ is a fitting parameter that quantifies the contribution of $\Delta\alpha_{\mathrm{Py}}$ to $\alpha_{\mathrm{inter}}$. With $\beta_{\mathrm{Py}} = 0.5$ in the following calculations, a normal positive $\Delta\alpha$ is reproduced for $T$ = 150 K, which increases monotonically with $\Delta\alpha_{\mathrm{Py}}$. In particular, an abnormal negative $\Delta\alpha$ is revealed in the $T$ = 20 K calculations, which decreases monotonically with $\Delta\alpha_{\mathrm{Py}}$. Note that the spin pumping by Py always induces a positive $\Delta\alpha_{\mathrm{Py}}$ to $\alpha_{\mathrm{Py}}$. A sufficiently large $\alpha_{\mathrm{inter}}$ can magically convert the positive $\Delta\alpha_{\mathrm{Py}}$ into a negative $\Delta\alpha$ to $\alpha_{\mathrm{FiM}}$, i.e., induce an anti-dissipation to the FiM resonator through the output of a spin current. The key to realizing this counterintuitive phenomenon is the presence of a sufficiently large $\alpha_{\mathrm{inter}}$. The calculated positive $\Delta\alpha$ for $T$ = 150 K and the negative $\Delta\alpha$ for $T$ = 20 K are in good agreement with the experimental results extracted from Fig. 3, thereby validating this phenomenological description with $\alpha_{\mathrm{inter}} \neq 0$. It is noteworthy that the above interpretation is based on the hypothesis that $\Delta\alpha_{\mathrm{Py}}$ correlates with $\alpha_{\mathrm{inter}}$. Further theoretical studies and numerical calculations are necessary to clarify the microscopic mechanisms underlying this hypothesis. Additionally, $\alpha_{\mathrm{FiM}}$ of the FMR mode can be reduced by $\alpha_{\mathrm{inter}}$ (the anti-dissipation effect), while the total dissipation of the full coupled system remains positive, as fulfilled in our theory[29].

Figure 4c,d show $\Delta\alpha$ and $\tilde{V}_{\mathrm{SP}}$ as a function of temperature in the range from $T$ = 10 K to $T$ = 200 K. A negative $\Delta\alpha$ and a significant $\tilde{V}_{\mathrm{SP}}$ are concurrently observed from $T$ = 10 K to $T$ = 40 K, compared to the positive $\Delta\alpha$ and the small $\tilde{V}_{\mathrm{SP}}$ for $T > T_M$, demonstrating a reduction in $\alpha_{\mathrm{FiM}}$ and a significantly enhanced $g_{\mathrm{eff}}^{\uparrow\downarrow}$ for $10\ \mathrm{K} \leq T \leq 40\ \mathrm{K}$. $\Delta\alpha$ for $T > T_M$ increases monotonically as the temperature approaches $T_M$, which can be well understood using Eq. (2) (detailed in Refs. 29 and 36). However, $\Delta\alpha$ for $T < T_M$ cannot be described using Eq. (2) due to the emergence of a singularity at $T$ = 50 K, where both $\Delta\alpha$ and $\tilde{V}_{\mathrm{SP}}$ exhibit a pronounced decline to negligible values. Given the temperature-independent $\Delta\alpha$ of the reference samples ($\alpha_{\mathrm{Py/Cu/Pt}} - \alpha_{\mathrm{Py/Cu}}$) shown in Fig. 4c, the singularity at $T$ = 50 K is irrelevant to the interface region. Still, it should be related to the dynamic properties of the FiM itself. To visualize the FiM dynamics for $T < T_M$, we plot the full $V(H)$ spectrum as a function of $f$ at $T$ = 10 K, $T$ = 30 K and $T$ = 50 K (see Extended Data Fig. 3). The right-handed (RH) FMR mode and the left-handed (LH) twisted mode can be clearly identified, with the twisted mode approaching the FMR mode as the temperature rises[18, 19]. The hybridization of two chiral modes then occurs at $T$ = 50 K and transforms the FMR mode into a linearly polarized precession mode (detailed in Ref. 37). Therefore, the negligible $\Delta\alpha$ and $\tilde{V}_{\mathrm{SP}}$ at $T$ = 50 K explicitly

confirms the emergence of a linearly polarized mode that carries no angular momentum. Apart from the singularity at $T$ = 50 K, the Gd-aligned phase consistently produces a much larger $\tilde{V}_{\mathrm{SP}}$ than the Py-aligned phase, demonstrating the Gd-aligned phase as an outstanding high-efficiency $j_{\mathrm{s}}$ source.

## Discussion and Outlook

The anti-dissipation phenomenon is related to the phase of the $\boldsymbol{M}_{\mathrm{Py}}$ and $\boldsymbol{M}_{\mathrm{Gd}}$ precessions. In the FMR mode, the dynamic components of the $\boldsymbol{M}_{\mathrm{Py}}$ and $\boldsymbol{M}_{\mathrm{Gd}}$ are always out-of-phase during precessions. Consequently, the inter-magnet contributions are destructive to the intra-magnet contributions, resulting in a reduction in $\alpha_{\mathrm{FiM}}$. A simple interpretation of the negative $\Delta\alpha$ is accessible if one assumes $\beta_{\mathrm{FiM}} = 1$ and $\gamma_{\mathrm{Gd}} = \gamma_{\mathrm{Py}}$ in a Py/Gd bilayer (one Gd layer and one Py layer). Equation (1) can be simplified as $\alpha_{\mathrm{FiM}} = \left(\sqrt{M_{\mathrm{Gd}}\alpha_{\mathrm{Gd}}} - \sqrt{M_{\mathrm{Py}}\alpha_{\mathrm{Py}}}\right)^2 / \left|M_{\mathrm{Gd}} - M_{\mathrm{Py}}\right|$. In the case of $M_{\mathrm{Gd}} > M_{\mathrm{Py}}$ (Gd-aligned phase) and $\alpha_{\mathrm{Gd}} > \alpha_{\mathrm{Py}}$, Py spin pumping induces an increase in $\alpha_{\mathrm{Py}}$, reducing $\alpha_{\mathrm{FiM}}$ ($\Delta\alpha < 0$). Conversely, in the case of $M_{\mathrm{Gd}} < M_{\mathrm{Py}}$ (Py-aligned phase) and when $\alpha_{\mathrm{Gd}} < \alpha_{\mathrm{Py}}$, Py spin pumping increases both $\alpha_{\mathrm{Py}}$ and $\alpha_{\mathrm{FiM}}$ ($\Delta\alpha > 0$). In short, a sufficiently large $\alpha_{\mathrm{inter}}$ is of crucial importance, while the ratio between $\alpha_{\mathrm{Gd}}$ and $\alpha_{\mathrm{Py}}$ is another vital parameter for realizing anti-dissipation from spin pumping.

In this simple model, it is particularly noteworthy that $\alpha_{\mathrm{FiM}}$ could reach zero if $M_{\mathrm{Gd}}\alpha_{\mathrm{Gd}} = M_{\mathrm{Py}}\alpha_{\mathrm{Py}}$. In other words, it is predicted that a dissipationless magnon mode could emerge in a two-sublattice system with a sufficiently large $\alpha_{\mathrm{inter}}$ when its damping is governed by electron-magnon scattering. Therefore, a metallic FiM with a sufficiently large $\alpha_{\mathrm{inter}}$ would be an optimal candidate for achieving an exceptionally low damping, comparable with the best record of magnetic insulators, while retaining compatibility with conventional device fabrication schemes.

The measured damping parameter $\alpha$ could contain extrinsic contributions. To investigate these extrinsic effects, several control experiments were conducted. First, in-plane FMR measurements might show contributions from two-magnon scattering (TMS), which can be suppressed by using an out-of-plane geometry[38]. The results from both in-plane and out-of-plane FMR measurements reveal a similar $\alpha$ across the entire temperature range, indicating that the TMS contribution due to the Pt capping layer is negligible (Supplementary Section 6). Second, microwave power-dependent measurements demonstrate that $\Delta\alpha$ remains largely unchanged over the entire power range for $T$ = 20 K and $T$ = 150 K, confirming the absence of nonlinear-damping contribution to the measured $\Delta\alpha$ (Supplementary Section 7). Third, a series of Py/Cu/Pt samples with varying Cu thicknesses were analyzed. The dependence of $\alpha$ on Cu thickness shows that a Cu spacer layer of 1 nm is sufficient to eliminate contributions from the magnetic proximity effect (MPE) (Supplementary Fig. S8). Consequently, the presence of MPE in the FiM/Cu(3 nm)/Pt sample is unexpected, while a Cu spacer layer of 3 nm can enhance the stability of the interface region in the FiM/Cu/Pt sample both physically and chemically when changing $t_{\mathrm{Pt}}$.

# Methods

## Sample fabrications

The Py/Gd multilayer samples were deposited on single crystalline $Al_2O_3(0001)$ substrates by DC magnetron sputtering under an Ar pressure of 3.5 mbar at room temperature. To obtain alternate layers of Py and Gd with different thicknesses, high-purity Py (99.95%) and Gd (99.9%) targets were sputtered at 50 W and 20 W, respectively, for different durations in sequence. The corresponding deposition rates were 1.2 nm/min for Py and 2.4 nm/min for Gd. The FiM multilayers for quantitative comparisons were deposited simultaneously on the same sample stage. So these FiM multilayers were identical. Potential sample-to-sample variability was eliminated and the damping change was solely due to the different capping layers.

After the growth of the FiM multilayers, capping layers of Cu and Cu/Pt were subsequently deposited under the same Ar pressure at room temperature. High-purity Cu (99.999%) and Pt (99.95%) targets were used, with sputtering powers of 15 W and 20 W, respectively. The deposition rates for Cu and Pt were 1.5 nm/min and 2.5 nm/min.

No additional protective layer has been applied to the FiM/Cu and FiM/Cu/Pt samples. Our measurements are conducted under ultrahigh-vacuum conditions. Oxidation-induced effects can be excluded in our measurements. Furthermore, as demonstrated in Supplementary Fig. S3, the possibility of oxidation-induced effects had already been excluded.

## Measurements of static magnetization

The static magnetization of the samples was measured using a conventional Quantum Design Magnetic Property Measurement System (MPMS) SQUID magnetometer (temperature range 10–300 K with magnetic fields up to 70 kOe). The magnetic signals of the substrate were measured independently as background, thereby being subtracted from the total magnetization of the samples.

## AC-FMR measurements

In-plane and out-of-plane FMR measurements were carried out with a transmission coplanar waveguide (CPW) and a lock-in amplifier. A microwave signal with different frequencies and power was sent into the CPW, and an RF diode detector was connected to another port of the CPW. A pair of Helmholtz coils was used to generate the AC-modulating magnetic field with low frequency (211 Hz) and low amplitude (0.1 mT). The modulated RF signals were converted into voltage signals and synchronized with the lock-in amplifier. The signals measured by the lock-in amplifier reflect the field-modulated microwave absorption of magnetic samples. The samples were mounted face down on the CPW (separated from the CPW by an insulating layer). The entire assembly was affixed at one end of a customized variable temperature insert (VTI), which is inserted into a Cryogenic Ltd Cryogen-free Vector Magnet with 20 kOe vector field in any direction. The in-plane and out-of-plane FMR measurements were performed by applying an external magnetic field $\boldsymbol{H}$ in-plane or out-of-plane of the sample.

In compensated ferrimagnets, spin dynamics should be described by a two-sublattice model which introduces a $2 \times 2$ Gilbert damping matrix rather than a scalar damping parameter (Supplementary Section 5). This Gilbert damping matrix can capture distinct damping channels. The rebalancing of these distinct damping channels governs the decay rate of a compensated ferrimagnet. Consequently, the normalized decay rate, quantified by the effective damping parameter, exhibits an enhancement near the compensation temperature. Thus, the effective damping parameter is well-defined when interpreting conventional FMR experiments using the two-sublattice model.

## Spin pumping measurements

Spin pumping measurements were conducted by recording a voltage along the Pt bar using a lock-in technique. The microwave power $P_{\text{app}}$ was monitored simultaneously by a microwave power sensor (R&S NRP50T). The microwave power is modulated at a frequency of 947 Hz. The voltage along the Pt bar is therefore modulated and measured by a lock-in amplifier. Resistivity measurements were conducted using a conventional four-probe technique with an electrical current I (0.1 mA) in a physical property measurement system (Quantum Design PPMS-9T system). The sample was patterned into a Hall bar by optical lithography and ion beam etching before resistivity measurements.

## Extraction of the FMR linewidth $\Delta H$

A Lorentzian derivative lineshape function can quantitatively express the FMR spectrum

$$\frac{dP}{dH} = P_{\text{sym}} \frac{\Delta H(H-H_{\text{res}})}{[(H-H_{\text{res}})^2+(\Delta H)^2]^2} + P_{\text{asym}} \frac{(H-H_{\text{res}})^2-(\Delta H)^2}{[(H-H_{\text{res}})^2+(\Delta H)^2]^2}. \tag{3}$$

Here $P_{\text{sym}}$ and $P_{\text{asym}}$ are the amplitude of symmetric and antisymmetric contributions. $H_{\text{res}}$ is the resonance field and $\Delta H$ is the linewidth corresponding to a half-width at half-maximum (HWHM). The combination of a symmetric Lorentzian curve and an antisymmetric Lorentzian curve can quantitatively express the spin pumping voltage ($V$) spectrum

$$V(H) = V_{\text{sym}} \frac{(\Delta H)^2}{(H-H_{\text{res}})^2+(\Delta H)^2} + V_{\text{asym}} \frac{-2\Delta H(H-H_{\text{res}})}{(H-H_{\text{res}})^2+(\Delta H)^2}. \tag{4}$$

$V_{\text{sym}}$ and $V_{\text{asym}}$ are the amplitude of the symmetric and antisymmetric curves, respectively. The FMR linewidth $\Delta H$ retrieved from the FMR spectrum and spin pumping voltage spectrum are consistent.

## Quantitative measurements of the spin pumping signal

To distinguish the spin pumping signals $V_{\text{sp}}$ from Spin Rectification Effect (SRE), such as anisotropic magnetoresistance (AMR) and anomalous Hall effect (AHE), we carried out angular dependent measurements of $V(H)$ signals following the conventional method. After extracting $V_{\text{sym}}$ and $V_{\text{asym}}$ from $V(H)$ curves, the angular dependences of $V_{\text{sym}}$ and $V_{\text{asym}}$ can be expressed as follows[20]

$$V_{\text{sym}} = V_{\text{sp}}\cos^3(\theta_M) + V_{\text{AHE}}^{\text{sym}}\cos(\theta_M) + V_{\text{AMR}}^{\text{sym}}\cos(2\theta_M)\cos(\theta_M), \tag{5}$$

$$V_{\text{asym}} = V_{\text{AHE}}^{\text{asym}}\cos(\theta_M) + V_{\text{AMR}}^{\text{asym}}\cos(2\theta_M)\cos(\theta_M). \tag{6}$$

Here $V_{\text{sp}}$ is the spin pumping signal due to the pure spin current. $V_{\text{AHE}}^{\text{sym}}$ and $V_{\text{AMR}}^{\text{sym}}$ are the symmetric components induced by AHE and AMR, respectively. $V_{\text{AHE}}^{\text{asym}}$ and $V_{\text{AMR}}^{\text{asym}}$ are the antisymmetric components induced by AHE and AMR, respectively. $\theta_M$ is the azimuthal angle of magnetization. The Py/Gd multilayer is a polycrystalline film sample, magnetic anisotropy is expected to be negligible in this system. Thus $\theta_M$ is equivalent to the azimuthal angle of the external field $\theta_H$ in our measurements (see Extended Data Fig. 2a,b for the experimental geometry). Extended Data Fig. 2c shows the angular dependence of $V_{\text{sym}}$ and $V_{\text{asym}}$ at $T$ = 10 K, which are well described by Eqs. (5) and (6).

## Normalization of the spin pumping signal

To achieve quantitative scaling, $V_{\mathrm{SP}}$ is normalized by the precession cone angle $\Theta_{\mathrm{res}}$, the normal metal resistance $R_{\mathrm{N}}$, the FMR frequency $f$, the Pt stripe width $w$, and the electron charge $e$ (i.e. $\tilde{V}_{\mathrm{SP}} = \frac{V_{\mathrm{SP}}}{\Theta_{\mathrm{res}}^2 R_{\mathrm{N}} f e w}$). Usually, the cone angle of resonance precession can be calculated as $\Theta_{\mathrm{res}} = h_{\mathrm{rf}}/\Delta H$. Here $h_{\mathrm{rf}}$ is the RF driving field for FMR, which is linearly proportional to $\sqrt{P_{\mathrm{mw}}}$ ($P_{\mathrm{mw}}$ is the microwave power). In our setup, $h_{\mathrm{rf}} \approx 2$ Oe for the output $P_{\mathrm{mw}}$ of 50 mW. $\Delta H$ is the FMR linewidth. Thus $\Theta_{\mathrm{res}}$ is about $0.5°$ at $T = 150$ K. As shown in Extended Data Fig. 2d, the consistent $\tilde{V}_{\mathrm{SP}}$ are obtained at different frequencies, confirming the validation of the normalization.

## Thickness dependence of the spin pumping signal and determination of the spin mixing conductance

For the sake of a quantitative understanding, the $t_{\mathrm{Pt}}$-dependent $\Delta\alpha$ and $\tilde{V}_{\mathrm{SP}}$ is calculated by taking into account the interfacial spin backflow

$$\Delta\alpha = g_{\mathrm{eff}}^{\uparrow\downarrow} \left[ 1 - \frac{g_{\mathrm{eff}}^{\uparrow\downarrow}}{g_{\mathrm{eff}}^{\uparrow\downarrow} + \frac{2}{3} k_{\mathrm{F}}^2 \frac{l_{\mathrm{mf}}}{\lambda_{\mathrm{sd}}} \tanh\left(\frac{t_{\mathrm{Pt}}}{\lambda_{\mathrm{sd}}}\right)} \right] \frac{g\mu_{\mathrm{B}}}{4\pi M_{\mathrm{FiM}} t_{\mathrm{FiM}}}, \tag{7}$$

$$\tilde{V}_{\mathrm{SP}} = g_{\mathrm{eff}}^{\uparrow\downarrow} \left[ 1 - \frac{g_{\mathrm{eff}}^{\uparrow\downarrow}}{g_{\mathrm{eff}}^{\uparrow\downarrow} + \frac{2}{3} k_{\mathrm{F}}^2 \frac{l_{\mathrm{mf}}}{\lambda_{\mathrm{sd}}} \tanh\left(\frac{t_{\mathrm{Pt}}}{\lambda_{\mathrm{sd}}}\right)} \right] \theta_{\mathrm{SH}} \lambda_{\mathrm{sd}} \tanh\left(\frac{t_{\mathrm{Pt}}}{2\lambda_{\mathrm{sd}}}\right). \tag{8}$$

Here $g_{\mathrm{eff}}^{\uparrow\downarrow}$ is the effective spin mixing conductance determined by the Py/Cu and Cu/Pt interfaces and the spin resistance of Cu[26]. $l_{\mathrm{mf}}$, $\lambda_{\mathrm{sd}}$, $\theta_{\mathrm{SH}}$ and $k_{\mathrm{F}}$ are the mean free path, spin diffusion length, spin Hall angle and Fermi wave vector of Pt. $\mu_{\mathrm{B}}$ is the Bohr magnetron and $g$ is the Landé g-factor. $M_{\mathrm{FiM}}$ and $t_{\mathrm{FiM}}$ are the effective magnetization and the thickness of FiM. $g_{\mathrm{eff}}^{\uparrow\downarrow}$ and $\lambda_{\mathrm{sd}}$ are the fitting parameters in the calculations. The Fermi wave vector is $k_{\mathrm{F}} = 1.3 \times 10^{10}\ \mathrm{m}^{-1}$ in the calculations[39]. $l_{\mathrm{mf}}$ is calculated based on the measured resistivity of the Pt films. The mean free path is $l_{\mathrm{mf}} = 4.1\ \mathrm{nm}$ for $T = 150$ K and $l_{\mathrm{mf}} = 4.9\ \mathrm{nm}$ for $T = 20$ K. The other parameters are retrieved from the literature[40,41]. As shown in Figs. 3a and 3b, the $t_{\mathrm{Pt}}$-dependent $\Delta\alpha$ and $\tilde{V}_{\mathrm{SP}}$ can be effectively described by Eqs. 7 and 8, which include the effect of spin backflow. The calculations using Eqs. 7 and 8 yield the consistent $\lambda_{\mathrm{sd}}$ ($\lambda_{\mathrm{sd}} = 8.1 \pm 0.3$ nm for $T = 150$ K and $\lambda_{\mathrm{sd}} = 10.4 \pm 1.1$ nm for $T = 20$ K). The slightly extended $\lambda_{\mathrm{sd}}$ at lower temperatures could be attributed to the increasing conductivity of Pt film[42]. Meanwhile, the effective spin mixing conductance is also addressed in the calculations. For $T = 150$ K, $g_{\mathrm{eff}}^{\uparrow\downarrow} = 13.8 \pm 0.3\ \mathrm{nm}^{-2}$ is comparable to the reported values. In contrast, a significant $g_{\mathrm{eff}}^{\uparrow\downarrow} = 85.8 \pm 1.7\ \mathrm{nm}^{-2}$ is obtained for $T = 20$ K.

Note that the term of $\tanh\left(\frac{t_{\mathrm{Pt}}}{2\lambda_{\mathrm{sd}}}\right)$ in Eq. (8) characterizes the spin diffusion inside the Pt layer. Thus $\tilde{V}_{\mathrm{SP}}/\tanh\left(\frac{t_{\mathrm{Pt}}}{2\lambda_{\mathrm{sd}}}\right)$ removes the influence of $t_{\mathrm{Pt}}$ and exclusively quantifies the amplitude of the spin current $j_{\mathrm{s}}$ injected into the Pt layer, which approximates the amplitude of $j_{\mathrm{s}}$ pumped out of the FiM.

## Determinations of $\Delta\alpha_{\mathrm{Py}}$

Determining $\Delta\alpha_{\mathrm{Py}}$ for one Py layer within the Py/Gd multilayer is quite challenging. The $\Delta\alpha_{\mathrm{Py}}$ values obtained from the Py/Cu/Pt and Py/Cu samples (Fig. S3b) are not applicable here, as the spin-pumping intensities differ between the FiM/Cu/Pt and Py/Cu/Pt samples. To obtain a reasonable value of $\Delta\alpha_{\mathrm{Py}}$ for the FiM/Cu/Pt sample, we calculated $\Delta\alpha_{\mathrm{Py}}$ using the $g_{\mathrm{eff}}^{\uparrow\downarrow}$ obtained from the experiment

$$\Delta\alpha_{\mathrm{Py}} = g_{\mathrm{eff}}^{\uparrow\downarrow}\left[1-\frac{g_{\mathrm{eff}}^{\uparrow\downarrow}}{g_{\mathrm{eff}}^{\uparrow\downarrow}+\frac{2}{3}k_{\mathrm{F}}^{2}\frac{l_{\mathrm{mf}}}{\lambda_{\mathrm{sd}}}\tanh\left(\frac{t_{\mathrm{Pt}}}{\lambda_{\mathrm{sd}}}\right)}\right]\frac{g\mu_{\mathrm{B}}}{4\pi M_{\mathrm{Py}}t_{\mathrm{Py}}}. \tag{9}$$

Here $\lambda_{\mathrm{sd}}$ and $g_{\mathrm{eff}}^{\uparrow\downarrow}$ at $T$ = 150 K and $T$ = 20 K were determined via the fittings shown in Figs. 3a and 3b. We can obtain $\Delta\alpha_{\mathrm{Py}}$ as a function of $t_{\mathrm{Pt}}$ using Eq. 9. Given that $g_{\mathrm{eff}}^{\uparrow\downarrow}$ is six times larger at $T$ = 20 K than at $T$ = 150 K, $\Delta\alpha_{\mathrm{Py}}$ is also much larger at $T$ = 20 K than at $T$ = 150 K.

### Efficiency of spin pumping

The mechanism of spin pumping can be described in terms of electron-magnon scattering at a spin-conserving interface[10, 31]. By the conservation of angular momentum, the spin-current output with spin-up angular momentum corresponds to a reaction torque with spin-down angular momentum on the $\boldsymbol{M}_{\mathrm{Py}}$ precession[1], i.e., the scattering from minority states to majority states in the right-handed spin pumping (Supplementary Section 4). Conversely, the spin-current output in the left-handed spin pumping corresponds to the scattering from majority states to minority states (Supplementary Section 4). Note that the density of states (DOS) near the Fermi level ($E_{\mathrm{F}}$) governs the amplitude of electron-magnon scattering[43]. Given more occupied majority states and more unoccupied minority states near the $E_{\mathrm{F}}$, the amplitude of the majority-to-minority scattering is much larger than that of the minority-to-majority scattering[44,45]. Consequently, the left-handed spin pumping (Gd-aligned phase) should exhibit higher efficiency than the right-handed spin pumping (Py-aligned phase). Note that the asymmetry between the majority-to-minority scattering and the minority-to-majority scattering has been demonstrated in the experiments of spin-polarized inelastic electron-magnon scattering[46]. As revealed in an Fe thin film, the amplitude of majority-to-minority scattering is more than five times larger than that of minority-to-majority scattering[47].

As illustrated in Fig. 3b, the calculation of the $t_{\mathrm{Pt}}$-dependent $\tilde{V}_{\mathrm{SP}}$ reveals a significantly enhanced $g_{\mathrm{eff}}^{\uparrow\downarrow}$ in the left-handed spin pumping (Gd-aligned phase), which is six times larger than that observed in the right-handed spin pumping (Py-aligned phase). Analogous to the experiments of inelastic electron-magnon scattering, this enhanced $g_{\mathrm{eff}}^{\uparrow\downarrow}$ also evidence the asymmetry between the majority-to-minority scattering and the minority-to-majority scattering. A quantitative description of the enhanced $g_{\mathrm{eff}}^{\uparrow\downarrow}$ requires a quantum scattering theory of spin pumping.

## Acknowledgments

The authors thank Qingfeng Sun, Ran Cheng and Z. Q. Qiu for valuable discussions. We also thank Yahui Liu for her assistance. This work is supported by the National Key Research and Development Program of China (No. 2022YFA1405100, to J.L.), the National Natural Science Foundation of China (No. 11874072 (to J.L.), No. 12374130 (to Y.M.), No. 11974408 (to H.W.Z.)), the Research Council of Norway through its Centres of Excellence funding scheme (No. 262633, “QuSpin”, to A.B.), and the Strategic Priority Research Program of the Chinese Academy of Sciences (No. XDB33020300, to H.W.Z.).

## Author contributions

Kai Zhang and Y. X. Niu conducted the static and dynamic measurements. Penglu Zhao helped with the theoretical analysis. Tianxu Zhang helped with the dynamic measurements. Yang Meng grew samples and contributed to the writing of the manuscript. Hong-Wu Zhao helped with sample growth and participated in the discussion. C.H. Back and L. Chen participated in the discussion and contributed to the revision of the manuscript. Arne Brataas contributed to the modification of the theoretical analysis and the writing. Qian Niu contributed to the theoretical analysis and the writing. J. Li designed the experiments, analyzed the data, contributed to the theoretical analysis, and wrote the paper.

## Competing interests

The authors declare no competing interests.

## Data availability

All data are available in the manuscript or the supplementary materials.

## Additional information

Correspondence and request for materials should be addressed to Yang Meng: ymeng@iphy.ac.cn; Arne Brataas: Arne.Brataas@ntnu.no; Qian Niu: niuqian@ustc.edu.cn; J. Li: jiali83@pku.edu.cn.

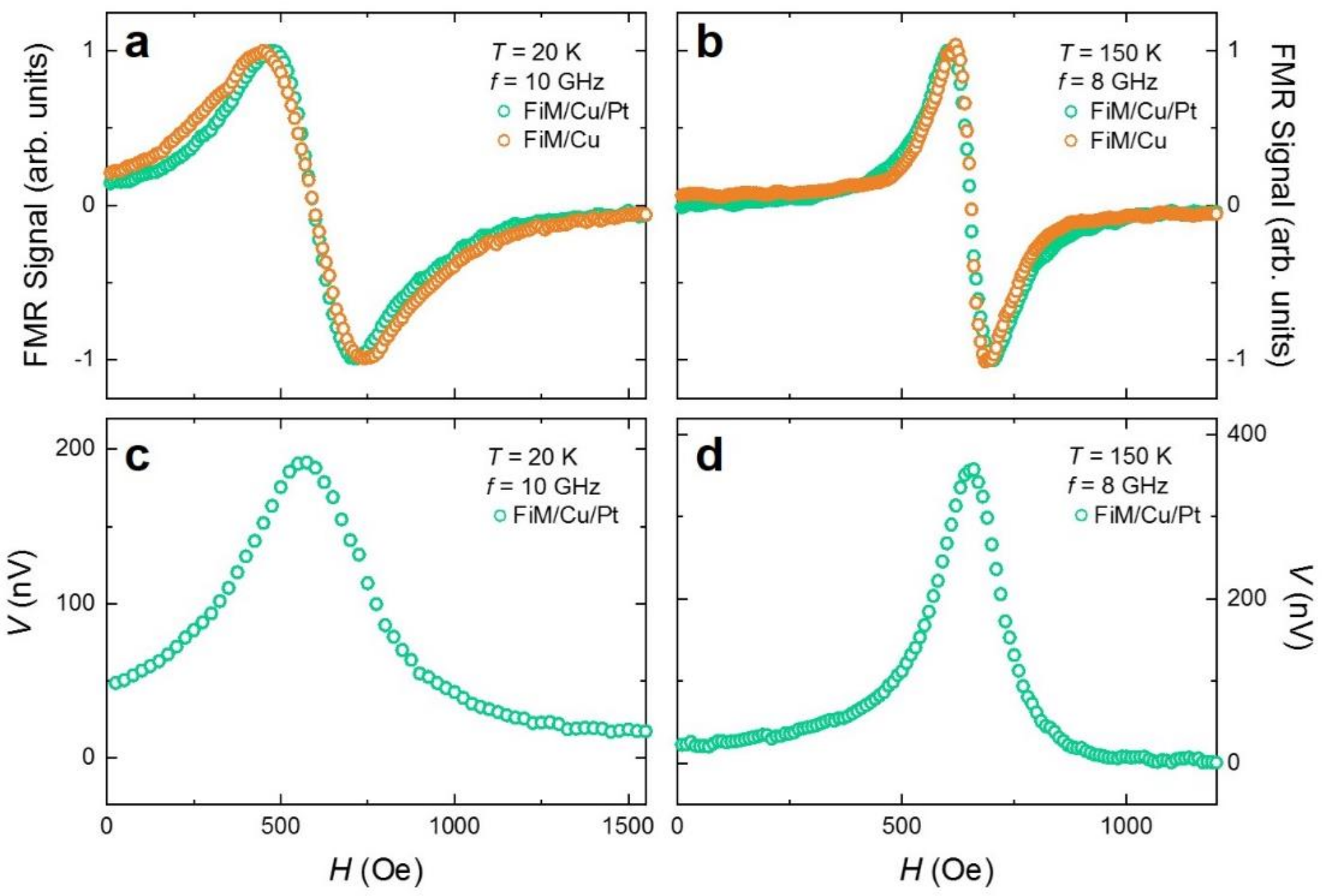

**Extended Data Fig. 1 | The FMR spectra and FMR-induced voltage ($V$) spectra with an extended range of $H$.** **a**,**b**, The FMR spectra of FiM/Cu/Pt and FiM/Cu samples at $T$ = 20 K (**a**) and $T$ = 150 K (**b**). **c**,**d**, The FMR-induced voltage ($V$) is measured in the FiM/Cu/Pt at $T$ = 20 K (**c**) and $T$ = 150 K (**d**).

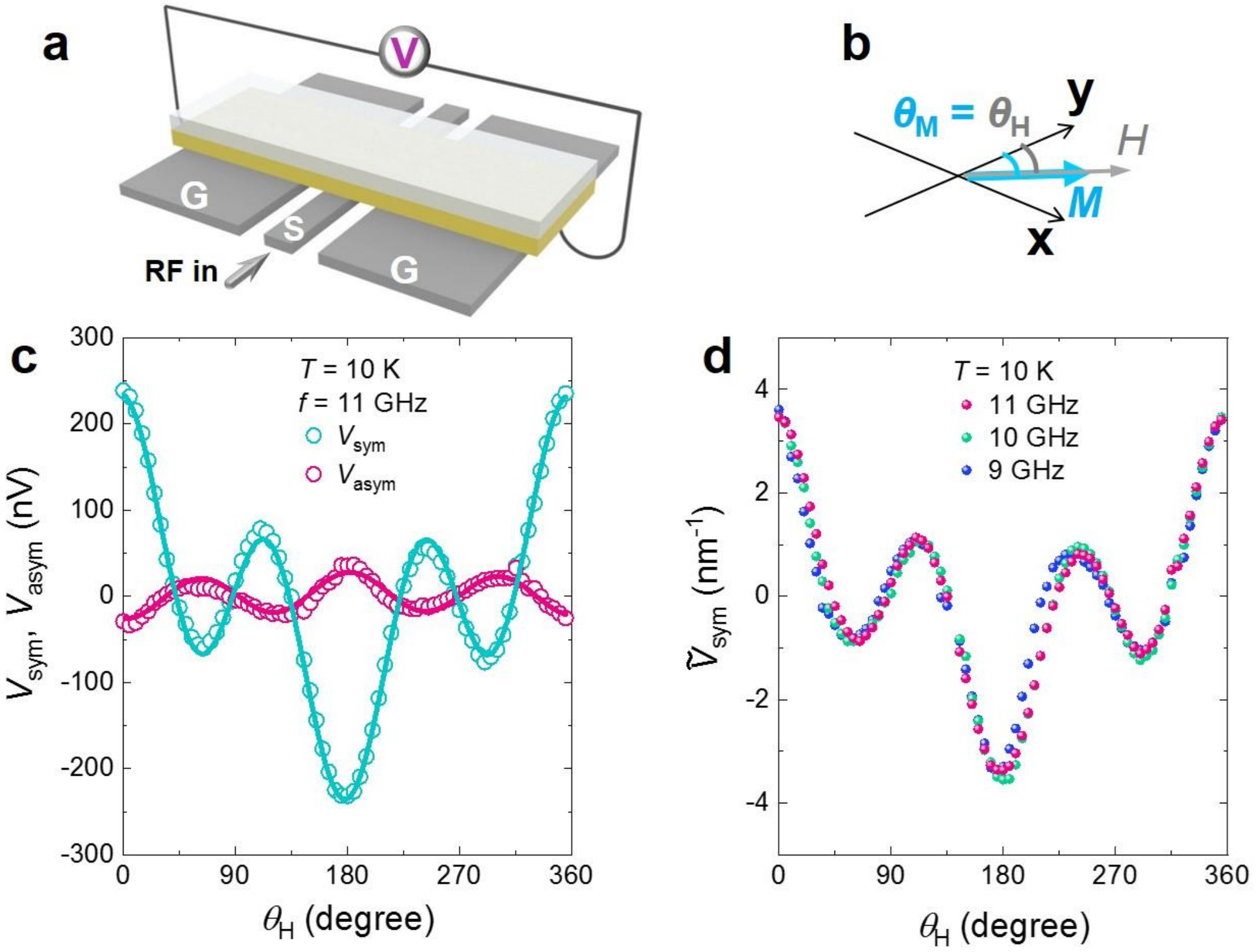

**Extended Data Fig. 2 | Field-angle-dependent spin pumping measurements**. **a**,**b**, Illustration of spin pumping measurements. The azimuthal directions of $\boldsymbol{H}$ ($\theta_H$) and $\boldsymbol{M}$ equilibrium ($\theta_M$) define the experimental geometry. **c**, Angular dependence of $V_{\text{sym}}$ and $V_{\text{asym}}$ at $T$ = 10 K ($f$ = 11 GHz). **d**, The normalized $V_{\text{sym}}$ signal $\tilde{V}_{\text{sym}}$ at $T$ = 10 K with $f$ = 9 GHz, $f$ = 10 GHz and $f$ = 11 GHz.

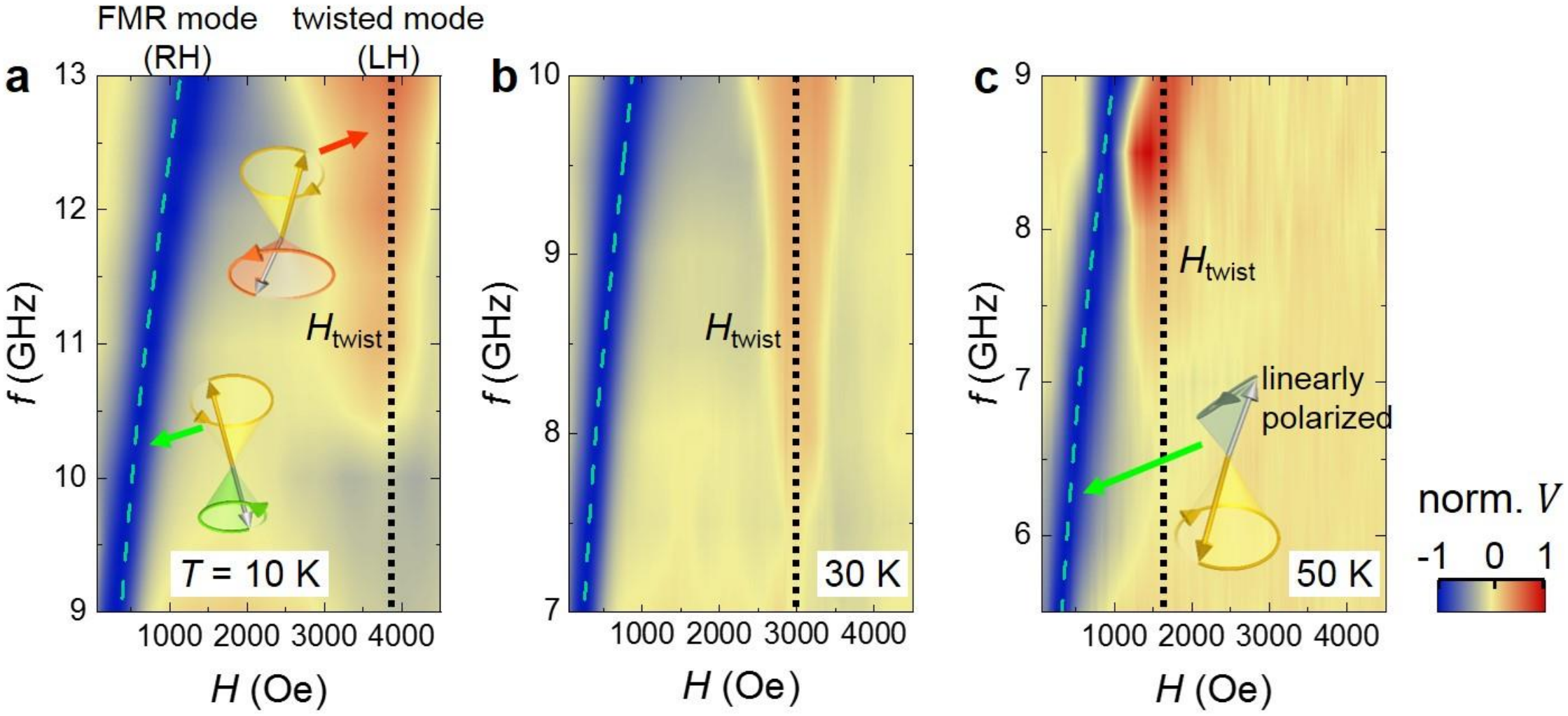

**Extended Data Fig. 3 | The hybridization of two chiral modes.** **a** to **c** plot the full $V(H)$ spectrum as a function of $f$ at $T$ = 10 K, $T$ = 30 K, and $T$ = 50 K. As the twisted mode (LH) approaches the FMR mode (RH), the hybridization of two chiral modes transforms the FMR mode to a linearly polarized precession mode at $T$ = 50 K. The linearly polarized mode carries no angular momentum, leading to the absence of a spin-pumping effect.